\documentclass[conference, 10pt, letterpaper]{IEEEtran}
\IEEEoverridecommandlockouts

\usepackage{hyperref}
\usepackage{cite}
\usepackage{amsmath,amssymb,amsfonts}
\usepackage{algorithmic}
\usepackage{graphicx}
\usepackage{textcomp}
\usepackage[dvipsnames]{xcolor}
\usepackage{graphicx}
\usepackage{subcaption}
\usepackage{adjustbox}   
\usepackage{booktabs}
\usepackage{comment}
\usepackage{xurl}
\def\BibTeX{{\rm B\kern-.05em{\sc i\kern-.025em b}\kern-.08em
    T\kern-.1667em\lower.7ex\hbox{E}\kern-.125emX}}
\usepackage{xspace}

\newcommand{\tinyskip}{\vspace{1pt}}
\newcommand{\mypar}[1]{\tinyskip\tinyskip\noindent\textbf{#1.}\xspace}

\newcommand{\sysname}{SAGER\xspace}
\newcommand{\maxgain}{44.9\xspace}

\begin{document}


\title{SAGER: Fine-Grained and Dynamic GPU Scheduling for SLM-Agent Serving
}
\author{
    \IEEEauthorblockN{
        Hyejung Hwang\textsuperscript{1},
        Jaeyoung Sim\textsuperscript{1},
        Yuhsing Li\textsuperscript{1},
        Ganghyun Kim\textsuperscript{1},
        Chaerim Lim\textsuperscript{1},
        Rathijit Sen\textsuperscript{2}, \\
        Sangming Jung\textsuperscript{3},
        Dongwook Kim\textsuperscript{3},
        Takki Yu\textsuperscript{3},
        Jinkyu Jeong\textsuperscript{1},
        Kwanghyun Park\textsuperscript{1,*}
    }
    \IEEEauthorblockA{
        \textsuperscript{1}Yonsei University BDAI Lab,
        \textsuperscript{2}Microsoft Gray Systems Lab,
        \textsuperscript{3}SK Telecom \\
        \{hyejung.hwang, jaeyoung.sim, yuhsing.li, kgh1030, chaerim.lim\}@yonsei.ac.kr,
        rathijit.sen@microsoft.com, \\
        \{tojsm, kimdw, takki.yu\}@sktelecom.com,
        jinkyu@yonsei.ac.kr,
        kwanghyun.park@yonsei.ac.kr
    }
}

\maketitle

\begingroup
\renewcommand\thefootnote{*}
\footnotetext{\textnormal{Corresponding author.}}
\endgroup

\begin{abstract}
Small Language Model (SLM) agents execute complex tasks through sequences of language-model invocations whose computational requirements evolve throughout execution. As agent sessions progress from lightweight planning to long-context reasoning, GPU demand shifts accordingly, making static resource allocation increasingly inefficient. Existing serving systems are unable to respond to these runtime changes, resulting in resource imbalance, excessive waiting time, and degraded responsiveness.
In this paper, we present \sysname, a fine-grained GPU resource scheduling framework that coordinates request scheduling and GPU resource provisioning for shared-GPU SLM-agent serving. By jointly determining invocation placement and GPU partition allocation, \sysname continuously aligns serving capacity with changing workload demand, reducing resource contention and improving responsiveness. We implement \sysname on Kubernetes using NVIDIA Multi-Instance GPU and evaluate it with state-of-the-art SLMs and agent workloads. \sysname{} achieves up to \maxgain{\small$\times$} lower per-invocation latency while consistently meeting latency objectives under dynamic workloads, outperforming static and coarse-grained baselines. 

\end{abstract}


\section{Introduction}\label{sec:intro}

AI agents are emerging as a key paradigm for automating complex,
multi-step tasks across domains such as software engineering,
healthcare, and finance~\cite{li2025review_llm_agents,
llm_agent_medicine_survey,llm_agent_finance_survey}. To
complete a user task, an agent decomposes it into multiple dependent
language-model invocations~\cite{li2025review_llm_agents,helium_agentic_serving}.
These invocations follow the natural flow of completing a task: the
agent decides what to do next (planning), calls a tool---such as a
search engine, code interpreter, or external API---when needed and
reads the result (tool use), and eventually produces an answer
(response synthesis). Many of these invocations are routine, narrowly scoped subtasks---bounded
by tool schema, application logic, or structured-output
formats---that do not require the full capability of the largest
available model. This makes Small Language Models
(SLMs) a natural serving target for such invocations~\cite{nvidia_slm, slm_agent_survey , gupta2026smalllanguagemodelsslms,effgen,slm_effect}. 
A recent study of representative open-source agents estimates that specialized SLMs could reliably replace approximately 40--70\% of LLM invocations~\cite{nvidia_slm}. Market forecasts point in the same direction: small, task-specific models are expected to be used at least $3\times$ more than general-purpose LLMs by 2027, and the SLM market is projected to grow from \$7.8B in 2023 to \$20.7B by 2030~\cite{gartner_small_models,grandview_slm_market}.

In SLM-based agent serving, small per-invocation savings compound across the workflow: each call to a compact SLM consumes less compute and finishes sooner than a call to a larger model, so these gains add up across a task's many invocations, reducing end-to-end completion time~\cite{nvidia_slm,cost_dynamic_reasoning}. This compact footprint also benefits deployment: GPUs continue to
grow in memory capacity, bandwidth, and compute capability~\cite{nvidia_vera_rubin},
while an SLM occupies only a fraction of a modern device's
resources~\cite{nvidia_slm}. Dedicating
an entire GPU to a single SLM replica would therefore waste most of its
capacity, making shared-GPU serving---colocating multiple SLM replicas on
one device---necessary for cost-effective SLM-agent
deployment.

\label{sec:intro_task}
\begin{figure}[t]
    \centering
    \includegraphics[width=1\columnwidth,trim={0pt 0pt 0pt 0pt},clip]{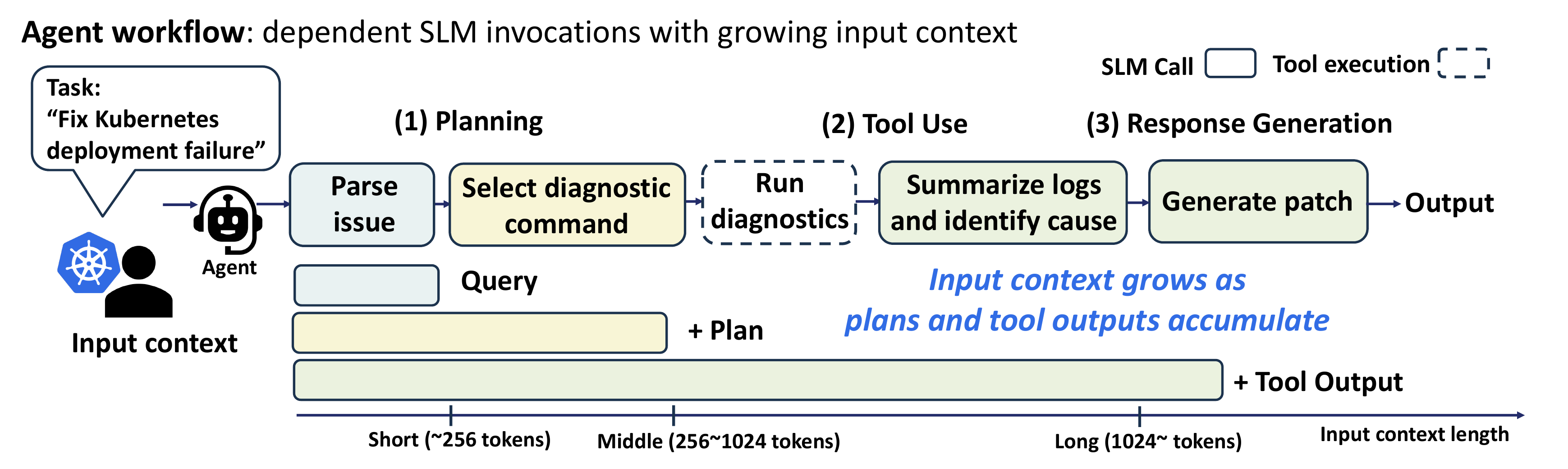}
\caption{
    SLM-agent workflow for a Kubernetes debugging
    task. The task unfolds into dependent SLM invocations
    whose input context grows as plans and tool outputs
    accumulate~\cite{helium_agentic_serving,autellix},
    falling into Short, Middle, and Long length classes~\cite{dynamollm}. 
}
    \label{fig:task}
\end{figure}

\mypar{Resource-Partitioned Serving and Its Limitations for SLM Agents}
Cluster orchestrators and job schedulers such as Kubernetes~\cite{k8s} and Slurm~\cite{slurm}
support shared-GPU serving by partitioning GPU resources across
colocated workloads. They typically do so through a
fixed GPU resource partitioning scheme applied to the cluster before
requests arrive: serving instances are deployed over the resulting GPU
partition layout~\cite{nvidia_gpu_operator_mig,slurm_gres_conf}. During
execution, routers perform \emph{coarse-grained} request routing under
the implicit assumption that replicas of the same service can handle requests
uniformly, distributing requests across the available serving
replicas~\cite{k8s}. However, the GPU partition layout itself
remains fixed throughout execution, making resource provisioning
\emph{static}. SLM-agent workloads violate this serving abstraction in two
ways.

The first is
\emph{subtask-level heterogeneity}: invocations within the same agent task
differ in input length and serving requirements. \autoref{fig:task} illustrates this pattern with an agentic Kubernetes debugging workflow, where dependent invocations grow longer as plans and tool outputs accumulate. Existing routers treat these invocations as interchangeable load, so short latency-sensitive calls can wait behind long-context calls, inflating their queueing delay through head-of-line blocking. For instance, in \autoref{fig:task}, a Short call such as \textit{parse issue}---the earliest step of the example agent workflow---can be queued behind a Long call from another session's response generation. The second is \emph{dynamic invocation demand}: the distribution of invocation lengths changes over time as agent sessions progress. A static serving pool configured for one workload phase can therefore become mismatched in the next. Replicas provisioned for previously dominant invocation lengths become underutilized, while invocations of the newly dominant lengths experience insufficient capacity, increasing queueing delay.

\vspace{-3pt}
\mypar{Towards Fine-grained, Dynamic Agent Serving}
The two limitations above expose a common challenge: queueing delay
depends jointly on \emph{where} invocations are routed and \emph{how
much} serving capacity is provisioned for each invocation length class.
SLM-agent serving requires jointly adapting
request routing and serving-pool provisioning, an approach realized by
\sysname. \sysname{} is a fine-grained, dynamic serving framework for SLM
agents. It uses an Offline Profiler to map invocation length classes to
suitable serving configurations, a Length-aware Router to dispatch each
invocation to a matched serving pool, and a MIG Pool Scheduler to reshape the
pool as the observed demand changes.

\vspace{-3pt}
\mypar{Novelty and Contributions}
To the best of our knowledge, \sysname{} is the first fine-grained, dynamic serving framework for shared-GPU SLM-agent serving that jointly adapts invocation routing and serving-pool composition to the observed invocation stream. Unlike existing systems that rely on coarse-grained routing over a fixed serving pool, \sysname{} coordinates these two decisions at runtime. The main contributions of this paper are as follows:
\vspace{-3pt}

\begin{itemize}
\item \textbf{SLM-Agent Serving Formalization
(\autoref{sec:sys_problem}).}
We formulate shared-GPU SLM-agent serving as a joint queue-management
problem where queueing delay depends on both invocation routing and
serving-pool composition.

\item \textbf{The \sysname{} Framework (\autoref{sec:sys_design}).}
We design and implement \sysname{}. It combines an Offline Profiler, Length-aware Router, and MIG Pool Scheduler to map tiers, route invocations, and reshape the serving pool as the invocation mix shifts. 

\item \textbf{Experimental Evaluation
(\autoref{sec:evaluation}).}
Experiments show that \sysname{} reduces p99 per-invocation response latency
by up to $44.9\times$ over static, coarse-grained baselines while keeping p99
TTFT nearly flat across short- and long-dominant workload compositions.
\end{itemize}



\section{Background and Motivation}

\label{sec:bg}

\label{sec:bg_motivation}
\begin{figure*}[t!]
    \centering
    \begin{subfigure}[t]{0.45\textwidth}
        \centering
        \includegraphics[width=\linewidth]{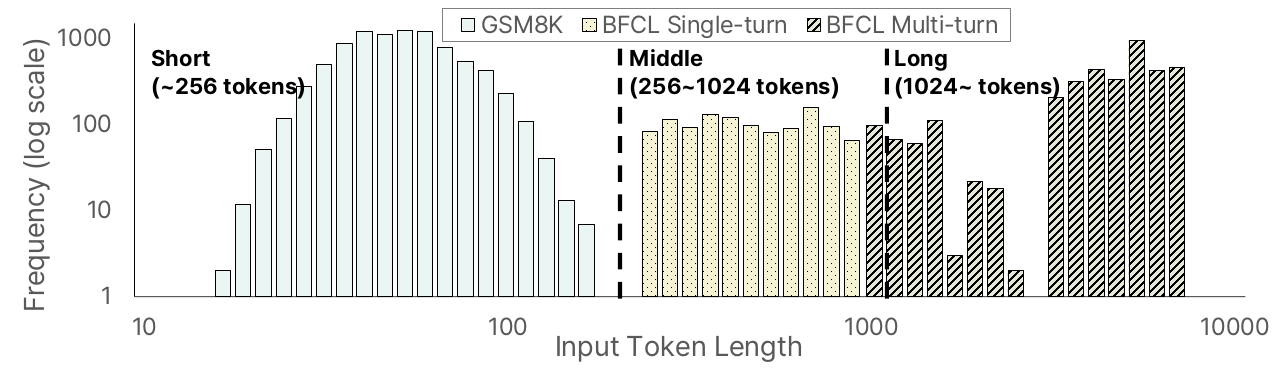}
        \subcaption{Input-length tier distribution across three agent workloads.}
        \label{fig:motiv_a}
    \end{subfigure}
    \hfill
    \begin{subfigure}[t]{0.3\textwidth}
        \centering
        \includegraphics[width=\linewidth]{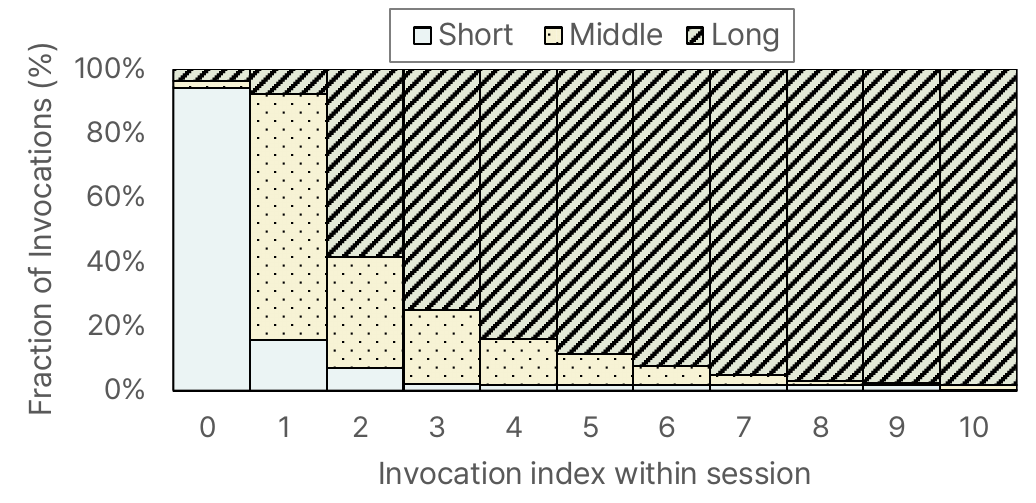}
        \subcaption{Input-length tier composition as agent sessions progress.}
        \label{fig:motiv_b}
    \end{subfigure}
    \hfill
    \begin{subfigure}[t]{0.2\textwidth}
        \centering
        \includegraphics[width=\linewidth]{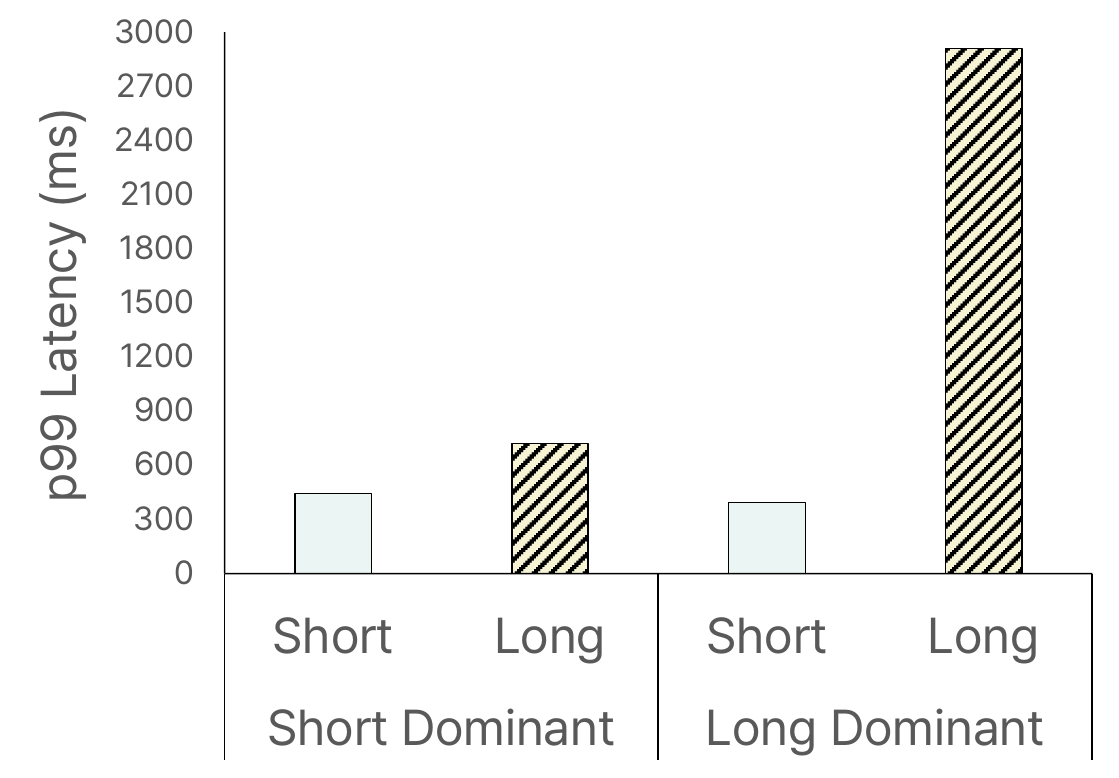}
        \subcaption{p99 latency under short- and long-dominant demand.}
        \label{fig:motiv_c}
    \end{subfigure}

    \caption{
    Agent-workload heterogeneity and dynamic demand in SLM-agent serving.
    (\subref{fig:motiv_a}) The three analyzed agent workloads~
    \cite{dataset_bfcl,dataset_gsm8k} span the Short, Middle, and Long
    input-length tiers used in prior LLM serving work~\cite{dynamollm}.
    (\subref{fig:motiv_b}) As agent sessions progress, the input-length tier
    composition shifts from short-dominant to longer-context-dominant as
    context accumulates~\cite{hf-agent-traces}.
    (\subref{fig:motiv_c}) On a single H100 GPU partitioned into a fixed MIG layout
    (one \texttt{3g.47gb} instance serving the Long tier, four
    \texttt{1g.12gb} instances serving the Short tier), p99 latency rises when
    demand shifts between short- and long-dominant workload compositions.
    }

    \label{fig:motiv_all}
\end{figure*}

\subsection{Resource-Partitioned Serving for SLM Agents}
\label{sec:bg_gpu_partitioning}

Modern NVIDIA GPUs, such as H100 and B200, provide several mechanisms for
sharing a physical GPU across multiple workloads. Two representative mechanisms
are NVIDIA Multi-Process Service (MPS)~\cite{nvidia_mps} and NVIDIA Multi-Instance GPU (MIG)~\cite{nvidia_mig}.
MPS allows multiple processes to execute concurrently on the same GPU and can
control their compute share, while MIG partitions the GPU into
hardware-isolated instances with dedicated compute and memory
resources. For SLM-agent serving, latency
predictability is critical because an agent task consists of dependent
invocations, and delay in one invocation can propagate to the end-to-end task
latency~\cite{parrot,autellix}. We therefore focus on MIG, whose hardware isolation provides a more
suitable substrate for colocating latency-sensitive SLM replicas~\cite{nvidia_gpu_consolidation, Villarrubia_2026}.

MIG implements this isolation by dividing a physical GPU into multiple GPU
instances. A MIG instance can host an independent
model-serving replica, allowing multiple replicas to run concurrently on the
same physical GPU. Each MIG instance is created from a hardware-supported
profile that fixes its compute and memory allocation. For example, on an H100 94GB GPU, the value before \texttt{g} denotes the number of compute (SM) slices, while the value before \texttt{gb} denotes memory capacity. Thus, \texttt{7g.94gb} represents the full GPU, whereas \texttt{1g.12gb} and \texttt{3g.47gb} provide smaller fractions of its compute and memory. These fractions
are discrete: users cannot request an arbitrary GPU fraction, and each
physical GPU must be configured using one valid partition layout drawn from
the supported profile set~\cite{nvidia_mig}. A layout determines how many MIG instances of each size exist on one physical GPU. For example, a layout such as $(4G,2G,1G)$ creates one $4G$ instance, one $2G$ instance, and one $1G$ instance, while a layout such as $(2G,2G,2G,1G)$ creates three $2G$ instances and one $1G$ instance. Across a cluster, different GPUs may use different layouts; the resulting serving pool is the sum of the instances created by all GPU layouts. Thus, choosing GPU layouts determines the cluster-wide pool composition: how many serving replicas of each MIG size can run concurrently.

\subsection{Motivation}
MIG-based resource partitioning makes shared-GPU SLM-agent serving practical by
providing hardware-isolated partitions for colocated replicas. The remaining
challenge is that a statically configured partitioned pool fixes the set of
serving instances available to the router, even as agent workloads evolve. We
now characterize two properties of agent workloads that make coarse-grained
routing over such a static resource-partitioned serving pool inefficient:
\emph{subtask-level heterogeneity} and \emph{dynamic invocation demand}.

\mypar{Subtask-level Request Heterogeneity}
A single agent task consists of language-model invocations with widely
different input contexts and serving requirements. To characterize this
heterogeneity, we analyze the input-length distributions of invocations from
three agent workloads: mathematical reasoning (GSM8K)~\cite{dataset_gsm8k},
single-turn tool calling (BFCL single-turn), and
multi-turn agentic interaction (BFCL multi-turn)~\cite{dataset_bfcl}.
Following the input-length dimension of DynamoLLM's tiering
scheme~\cite{dynamollm}, we classify invocations into three tiers: Short
($<$256 tokens), Middle (256--1023 tokens), and Long ($\geq$1024 tokens). 
As shown in \autoref{fig:motiv_a}, these workloads exhibit substantially
different input-length distributions and naturally span the Short, Middle, and
Long tiers. These tiers also differ in serving requirements: short invocations are
latency-sensitive, while longer invocations require larger resource allocations
to process longer contexts. As \autoref{sec:intro} describes, coarse-grained
routing treats these heterogeneous invocations as interchangeable load, leading
to placement mismatches: short latency-sensitive invocations can queue behind
long-context prefills, while long invocations can land on undersized
partitions, causing head-of-line blocking.

\mypar{Dynamic Invocation Demand} The input-length distribution of an agent session changes over time. As intermediate plans and tool outputs accumulate, later invocations carry longer input contexts and shift toward the Middle and Long tiers. We show this trend using 295 public agent-trace sessions from Hugging Face~\cite{hf-agent-traces}. Each trace is a session consisting of an ordered sequence of language-model invocations; we group invocations by their position in the session and measure the Short/Middle/Long tier distribution at each invocation index. As shown in \autoref{fig:motiv_b}, early invocations are mostly Short, whereas later invocations become increasingly Long-heavy as context accumulates. As illustrated in \autoref{fig:motiv_c}, a fixed GPU partitioning layout cannot absorb shifts between short- and long-dominant workload compositions. When the demand
shifts, the now-dominant tier receives too few matching instances, so
requests queue at that class while instances assigned to the other class are
less utilized. This queue buildup inflates p99 latency. Routing alone cannot
fix this because it can only choose among instances already present in the
current serving pool; it cannot create additional instances of the required MIG
size.

\section{System Model \& Problem Formulation}
\label{sec:sys_problem}
This section formalizes shared-GPU SLM-agent serving as a joint
queue-management problem. \autoref{sec:sys_model} first defines the request model, serving instance model, and resource model. \autoref{sec:problem} then gives the problem formulation, showing that queueing delay depends on both invocation routing and serving-pool composition. The system model and formulation below use the notation summarized in \autoref{tab:sys_notations}.

\subsection{System Model}
\label{sec:sys_model}
\subsubsection{Request Model}
We consider an SLM-agent serving system that receives a stream of
agent-generated inference requests. Each request $r_i$ is characterized by
its input token length $\ell_i^{\mathrm{in}}$; after service, it incurs an
observed latency $L_i$. Following the motivation in \autoref{sec:bg_motivation}, we use input length
as a resource-relevant proxy for serving behavior and classify requests into
three length tiers, $\mathcal{T}=\{S,M,L\}$, corresponding to Short, Middle,
and Long invocations, following the length-tier definitions of
DynamoLLM~\cite{dynamollm}. In our implementation, requests with fewer than
256 input tokens are classified as Short, requests with 256--1023 input
tokens as Middle, and requests with at least 1024 input tokens as Long. We
denote the tier of request $r_i$ by $t_i\in\mathcal{T}$.
Requests of tier $t$ share a tier-level latency target $\tau_t$. Time is divided into control intervals indexed by $h$. During each interval, the Length-aware Router tracks the observed tier distribution $\hat{\mathbf{f}}^{(h)}=[\hat{f}_S^{(h)},\hat{f}_M^{(h)},\hat{f}_L^{(h)}]$, where $\sum_{t\in\mathcal{T}}\hat{f}_t^{(h)}=1$. This distribution summarizes the recent workload mix and is reported to the MIG Pool Scheduler at the end of the interval.

\subsubsection{Serving Instance Model}
We consider a deployment with a set of compact SLMs selected by an upstream
deployment policy. For notation, we write $m_t$ for the model associated with
tier $t$ in \sysname{}'s tier-matched serving configuration. The tier-to-size mapping
$g:\mathcal{T}\rightarrow\mathcal{D}$ assigns each tier $t$ to a preferred MIG
size $g(t)$, where $\mathcal{D}$ is the set of MIG instance sizes defined in
the resource model below. Together, $(m_t,g(t))$ defines the serving
configuration for tier $t$. A serving instance is a deployed replica of one such configuration, running
model $m_t$ on one MIG instance of size $g(t)$. Incoming invocations assigned
to that serving instance wait in its queue. The Offline Profiler constructs $g$ before serving and enforces this
injectivity when selecting feasible sizes. The resulting configurations
$(m_t,g(t))$ are fixed over the serving horizon; online control only routes
requests over these configurations and changes the number of active instances
of each selected size. 

\subsubsection{Resource Model}                                                   

We consider a cluster of $N$ homogeneous GPUs, each supporting MIG
partitioning. Let $\mathcal{D}$ denote the set of available MIG instance
sizes, and let $\mathcal{K}$ denote the set of hardware-valid GPU
partition layouts supported by the target platform. Each layout
$k\in\mathcal{K}$ denotes a feasible partition combination of one
physical GPU. For compact notation, we abbreviate MIG profiles by their compute-slice count:
$1G$ denotes a one-slice profile, $2G$ a two-slice profile, and so on. The
associated memory capacity is platform-specific; for example, one-slice
profiles have different memory suffixes on H100 and B200 GPUs. Our formulation
uses the slice-count notation only to represent relative MIG sizes and valid
layout combinations, while the actual profile set is determined by the target
platform. 
We encode each layout as a count vector
$\mathbf{v}_k=(v_{kd})_{d\in\mathcal{D}}$, where $v_{kd}$ is the number of
$d$-sized instances in layout $k$. For example, when
$\mathcal{D}=\{1G,2G,3G,4G,7G\}$, the layout $k=(4G,2G,1G)$ is represented
as $\mathbf{v}_k=(1,1,0,1,0)$. Each GPU is configured with exactly one layout, while different GPUs in
the cluster may use different layouts. We therefore represent the
cluster-wide deployment by the number of GPUs assigned to each layout.
Let $n_k^{(h)}$ be the number of GPUs configured with layout $k$ during
control interval $h$. We collect these counts into the layout-count
vector $\mathbf{n}^{(h)}=(n_k^{(h)})_{k\in\mathcal{K}}$. The resulting
MIG pool composition is
\begingroup
\setlength{\abovedisplayskip}{3pt}
\setlength{\abovedisplayshortskip}{3pt}
\setlength{\belowdisplayskip}{-4pt}
\setlength{\belowdisplayshortskip}{-4pt}
\[
    c_d^{(h)}
    =
    \sum_{k\in\mathcal{K}} n_k^{(h)} v_{kd},
    \quad \forall d\in\mathcal{D}.
\]
\endgroup

The pool composition vector
$\mathbf{c}^{(h)}=(c_d^{(h)})_{d\in\mathcal{D}}$ remains fixed within
interval $h$. Given the tier-to-size mapping $g$, tier $t$'s
preferred serving pool consists of the $c_{g(t)}^{(h)}$ active
serving instances of size $g(t)$.  
\begin{table}[t]
\caption{Key notations used in Sections~\ref{sec:sys_problem} and~\ref{sec:sys_design}.}
\label{tab:sys_notations}
\footnotesize
\centering
\renewcommand{\arraystretch}{1.15}
\begin{tabular}{@{}p{0.1\columnwidth} p{0.8\columnwidth}@{}}
\hline
\textbf{Notation} & \textbf{Description} \\
\hline
$t\in\mathcal{T}$ & Request tier drawn from the tier set $\{S,M,L\}$ \\
$k\in\mathcal{K}$ & MIG layout drawn from the valid layout set \\
$d\in\mathcal{D}$ & MIG size drawn from the available size set \\
$N$ & Number of physical GPUs in the cluster \\
$h$ & Index of the control interval \\
$\mathcal{D}^{\mathrm{feas}}_t$ & SLO-feasible MIG sizes for tier $t$ \\
$m_t$ & Compact SLM associated with tier $t$ \\
$g(t)$ & Preferred MIG size selected for tier $t$ \\
$x_{t,d}$ & Largest SLO-satisfying request rate for tier $t$ on size $d$ \\
$\tau_t$ & Tier-level latency target \\
$\pi$ & Online routing policy from invocations to instances \\
$\hat{\mathbf{f}}^{(h)}$ & Observed tier distribution in interval $h$ \\
$\mathbf{c}^{(h)}$ & Pool-composition vector; entry $c_d^{(h)}$ counts size-$d$ instances \\
$\mathbf{n}$ & Layout-count vector; entry $n_k$ counts GPUs using layout $k$ \\
$\mathcal{I}_t(\mathbf{n},g)$ & Active tier-matched serving instances for tier $t$, given layout counts $\mathbf{n}$ and mapping $g$ \\
\hline
\end{tabular}
\vspace{1pt}
\end{table}

\subsection{Problem Formulation}
\label{sec:problem}

An agent session completes through dependent SLM invocations, so delay at individual invocations accumulates into user-visible session latency. \sysname{} therefore formulates serving at the invocation level and optimizes over the request stream $\mathcal{R}$ served during a horizon. Each invocation latency is $L_i=W_i+S_i$, where $W_i$ is the queueing
delay before service begins and $S_i$ is the service time, i.e., the
non-queueing inference time spent on the serving instance.
\sysname{} does not optimize the inference execution time online.  Instead,
before serving begins, the Offline Profiler selects the MIG sizes whose
profiled serving behavior satisfies each tier's latency SLO. We denote this offline-determined feasible
set by $\mathcal{D}^{\mathrm{feas}}_t$ and defer its construction to
\autoref{sec:offline_profiler}. The online optimization therefore focuses on
minimizing the queueing component $W_i$.

For readability, we omit the control-interval index $h$ and formulate
the joint serving objective in \eqref{eq:problem_queue_obj} as minimizing
aggregate queueing delay, where the routing policy $\pi$ determines which
serving instance queue each invocation joins and the layout-count vector
$\mathbf{n}$ determines the composition of the serving pool:
{
\allowdisplaybreaks[4]
\setlength{\abovedisplayskip}{3pt}
\setlength{\belowdisplayskip}{3pt}
\setlength{\abovedisplayshortskip}{3pt} 
\setlength{\belowdisplayshortskip}{3pt}
\begin{align}
\min_{\pi,\,\mathbf{n}} \quad
& \sum_{r_i\in\mathcal{R}} W_i(g,\pi,\mathbf{n},r_i)
\label{eq:problem_queue_obj} \\
\text{s.t.} \quad
& \pi(r_i)\in\mathcal{I}_{t_i}(\mathbf{n},g),
&& \forall r_i\in\mathcal{R}, \label{eq:problem_routing_feas} \\
& c_d = \sum_{k\in\mathcal{K}} n_k v_{kd},
&& \forall d\in\mathcal{D}, \label{eq:problem_pool_composition} \\
& \sum_{k\in\mathcal{K}} n_k = N,\quad n_k\in\mathbb{Z}_{\geq 0},
&& \label{eq:problem_layout_budget} 
\end{align}
}

Here, $\mathcal{I}_{t_i}(\mathbf{n},g)$ denotes the active tier-matched serving instances eligible to serve tier $t_i$: $g$ fixes its preferred size $g(t_i)$, and $\mathbf{n}$ fixes how many instances of that size are active; $c_d$ denotes the number of provisioned size-$d$ instances. Constraints~\eqref{eq:problem_routing_feas}--\eqref{eq:problem_layout_budget} respectively restrict each invocation to an eligible instance, define the pool composition induced by the chosen layouts, and bound the deployment to $N$ hardware-valid layouts. The mapping $g$ is fixed by the Offline Profiler before online serving, so the online problem optimizes routing and layout counts given this fixed mapping.

\section{System Design}
\label{sec:sys_design}

\subsection{System Overview}
\label{sec:overview}
\begin{figure}[t]
    \centering
    \includegraphics[width=1\columnwidth,trim={1pt 0pt 0pt 0pt},clip]{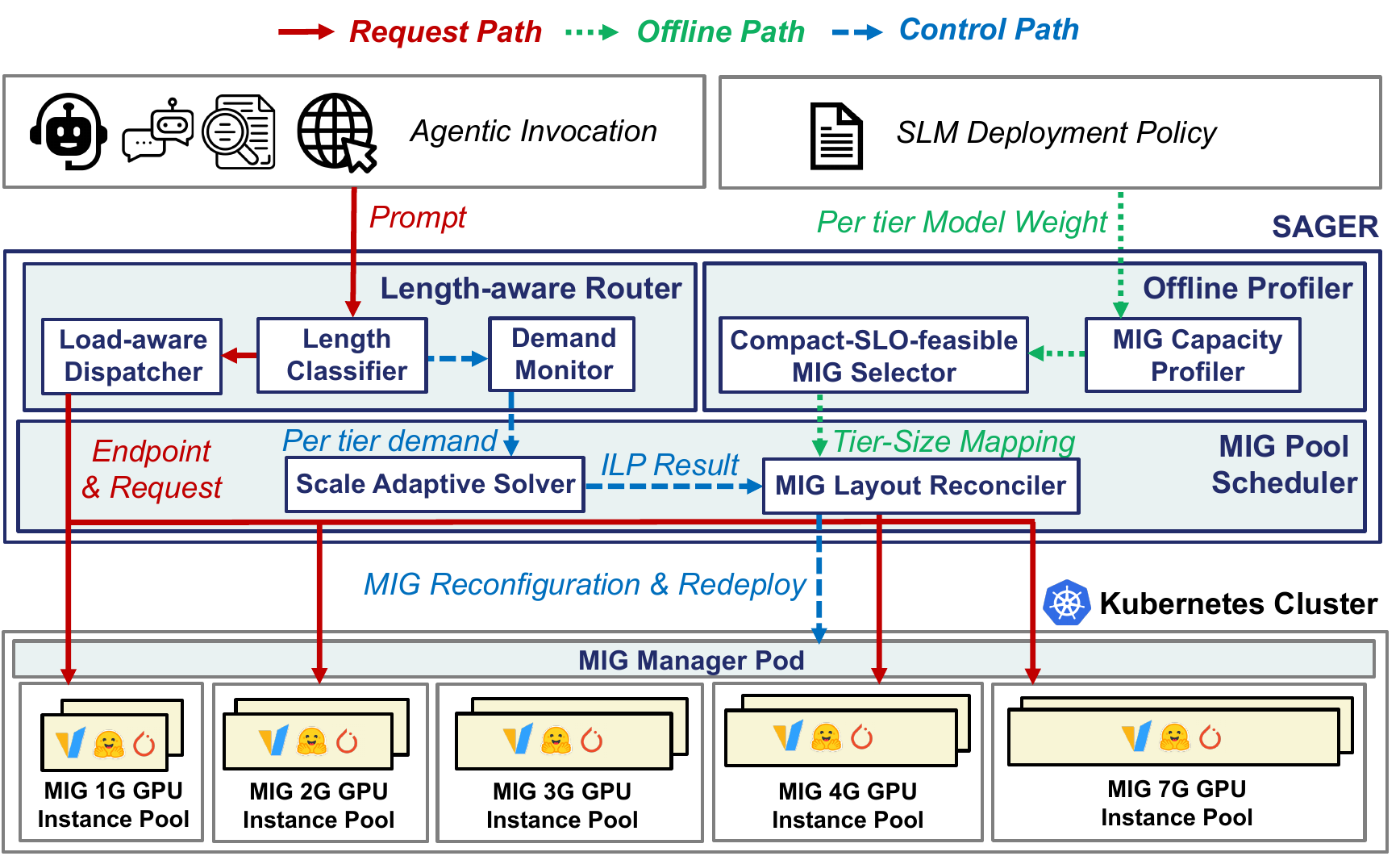}
    \caption{\sysname{}'s three main components and their integration with a Kubernetes\mbox{-}based serving framework.}
    \label{fig:architecture}
\end{figure}

To address the shared-GPU SLM-agent serving problem formulated in \autoref{sec:problem},
we designed \sysname{}, a framework for routing and provisioning SLM-agent
invocations on MIG-partitioned GPUs. \autoref{fig:architecture} shows its three
cooperative components, which operate at different timescales. The
\textit{Offline Profiler} (\autoref{sec:offline_profiler}) runs once before
serving and maps each request tier to its preferred MIG size. At runtime, the
\textit{Length-aware Router} (\autoref{sec:request_router}) classifies each
invocation by input length, dispatches it to the preferred serving pool, and
tracks the observed tier distribution. The \textit{MIG Pool Scheduler}
(\autoref{sec:mig_pool_scheduler}) consumes this summary and, when the
mix has shifted, re-partitions GPUs and redeploys the affected replicas.
Together, these components close the loop between observed invocation demand
and the MIG serving layout. The components below use the notation summarized in \autoref{tab:sys_notations}.

\subsection{Offline Profiler}
\label{sec:offline_profiler}
The Offline Profiler determines the MIG size to use for each request tier before serving begins. It profiles candidate MIG sizes for each tier, filters out
sizes that cannot meet the tier's latency target, and fixes the tier-to-size mapping used by the Length-aware Router and MIG Pool Scheduler.

\subsubsection{Problem Definition}
\label{sec:offline_profiler_problem}
The core task of the Offline Profiler is to select one preferred MIG size for
each request tier. Recall from \autoref{sec:problem} that
$\mathcal{D}^{\mathrm{feas}}_t$ denotes the MIG sizes that can serve tier $t$
while meeting its latency target. Among these feasible sizes, the Offline Profiler selects a compact
SLO-feasible MIG size for each tier while keeping preferred serving pools
distinct across tiers. Choosing compact SLO-feasible sizes preserves each tier's profiled latency-SLO
feasibility while leaving more GPU capacity for the MIG Pool Scheduler to instantiate additional replicas when a tier becomes overloaded. The resulting tier configuration, consisting of the
assigned model $m_t$ and preferred MIG size $g(t)$, is then fixed online.

\subsubsection{Feasible-Set Construction}
To construct $\mathcal{D}^{\mathrm{feas}}_t$ and select the preferred
tier-to-size mapping $g$, \sysname{} runs the Offline Profiler once before
serving. The Offline Profiler uses synthetic or replayed requests whose input lengths
follow the tier definitions. For each tier $t$ and candidate MIG size $d$, the
Profiler deploys the tier model $m_t$ on a size-$d$ MIG instance and measures
the largest request rate it can sustain while meeting the tier SLO. It evaluates $N_{\mathrm{iter}}$ arrival-rate points sampled from $[\lambda_{\min},\lambda_{\max}]$, where $\lambda$ denotes the request rate sent
to that instance. Each rate point is run after warm-up and evaluated using
steady-state p99 TTFT. Following DynamoLLM's tier-level SLO
convention~\cite{dynamollm}, we use p99 TTFT targets
$\tau_S/\tau_M/\tau_L=250/400/2000$~ms. The largest offered rate whose p99 TTFT
remains within $\tau_t$ is recorded as the per-instance capacity $x_{t,d}$,
along with the mean in-flight concurrency observed at that knee, which later serves
as the Length-aware Router's saturation threshold $\theta_j$
(\autoref{sec:request_router}); sizes that cannot host $m_t$ or meet the SLO are excluded.

After constructing $\mathcal{D}^{\mathrm{feas}}_t$, the Offline Profiler
selects a compact SLO-feasible MIG size for each tier. When multiple tiers
would otherwise select the same size, it assigns tiers in ascending model-size
order to keep preferred serving pools distinct. This keeps $g$ injective, so
each tier has a distinct preferred serving pool for routing and provisioning.
The measured capacities $x_{t,d}$ are used offline to construct
$\mathcal{D}^{\mathrm{feas}}_t$ and select $g$; at runtime, the Length-aware
Router and MIG Pool Scheduler use the resulting tier-to-size mapping.

\subsection{Length-aware Router}
\label{sec:request_router}

The Offline Profiler fixes which MIG size each tier should prefer, but routing must
still react at per-invocation timescale. The Length-aware Router is the online control point that enforces the tier-to-size mapping at per-invocation timescale and routes each request to a low-load replica in its pool.

\subsubsection{Problem Definition}
\label{sec:request_router_problem}

Within a control interval $h$, the pool composition $\mathbf{c}^{(h)}$ and the
tier configuration $(m_t,g(t))$ are fixed. The Length-aware Router's core task
is to implement an online policy $\pi$ that maps each incoming request to one
active serving instance in its tier-matched pool,
$\pi(r_i)\in\mathcal{I}_{t_i}(\mathbf{n}^{(h)},g)$, as in
\autoref{sec:problem}. Because each tier is served by the fixed configuration
$(m_t,g(t))$, the Length-aware Router does not change the model or MIG size assigned to a
request; it only selects among active replicas in that pool.


\subsubsection{Routing Policy}
Because routing sits on the per-request critical path (a $\mu$s-scale
budget), the Length-aware Router uses a lightweight greedy policy based on the
current in-flight load of each replica. We say that an instance $j$ is
saturated when its in-flight load $q_j$ reaches the profiled SLO-knee threshold
$\theta_j$. The Length-aware Router instantiates $\pi$ as follows: it
classifies $r_i$ by input length $\ell_i^{\mathrm{in}}$, identifies the
tier-matched pool for $t_i$, and dispatches $r_i$ to the least-loaded
non-saturated instance ($\arg\min_j q_j$ subject to $q_j<\theta_j$) within that
pool, incrementing a per-tier counter $A_{t_i}$. At
each interval boundary, the Length-aware Router reports the observed tier distribution
$\hat{\mathbf{f}}^{(h)}=[A_S,A_M,A_L]\,/\,\sum_{t}A_t$ to the MIG Pool Scheduler and
resets the counters, providing the compact workload summary that drives
provisioning (\autoref{sec:mig_pool_scheduler}).

\subsection{MIG Pool Scheduler}
\label{sec:mig_pool_scheduler}

While the Length-aware Router reacts to each invocation, it cannot change the
serving instances created by the current MIG layout. As sessions progress, the
tier mix can shift, overloading one preferred pool while others remain
underutilized. The MIG Pool Scheduler periodically reshapes the MIG serving
pool so that tier-matched serving capacity follows the observed
Short/Middle/Long invocation mix while avoiding unnecessary GPU
reconfiguration.
\subsubsection{Problem Definition}
\label{sec:mig_MIG Pool Scheduler_problem}

The core task of the MIG Pool Scheduler is to revise the MIG-pool composition
at each control interval according to the observed Short/Middle/Long tier mix.
Directly minimizing the aggregate queueing delay $\sum_i W_i$ would require
future arrivals and exact queue dynamics. The MIG Pool Scheduler therefore uses the
mismatch between each tier's provisioned instance count and the instance count
proportional to the observed request distribution as a tractable proxy for
queueing pressure: a tier that is under-provisioned relative to its observed
request share is the one most likely to see requests queue up. At the end of
interval $h$, the Length-aware Router reports the observed tier distribution
$\hat{\mathbf{f}}^{(h)}$. The MIG Pool Scheduler chooses the next MIG layout, which
induces the next pool composition $\mathbf{c}^{(h+1)}$. For tier $t$, the candidate layout actually gives it $c_{g(t)}^{(h+1)}$
preferred instances. If the pool were instead split in proportion to the
observed request mix, tier $t$ would get
$\hat{f}_t^{(h)}\sum_{t'\in\mathcal{T}} c_{g(t')}^{(h+1)}$ preferred
instances.
The resulting provisioning mismatch is
{
\setlength{\abovedisplayskip}{3pt}
\setlength{\belowdisplayskip}{3pt}
\setlength{\abovedisplayshortskip}{3pt}
\setlength{\belowdisplayshortskip}{3pt}
\begin{equation}
\label{eq:load_imbalance}
\gamma(\mathbf{c}^{(h+1)},\hat{\mathbf{f}}^{(h)})
=
\max_{t\in\mathcal{T}}
\left|
c_{g(t)}^{(h+1)}
-
\hat{f}_t^{(h)}
\sum_{t'\in\mathcal{T}} c_{g(t')}^{(h+1)}
\right|.
\end{equation}
}
A smaller provisioning mismatch $\gamma$ means that the preferred-instance
counts in the next pool are closer to the counts implied by the observed
invocation mix. When $\gamma=0$, every tier receives exactly the number of preferred instances
implied by its observed request share. The MIG Pool Scheduler minimizes this provisioning mismatch while penalizing unnecessary MIG reconfiguration.

\subsubsection{Adaptive Pool Provisioning}
To compute the next MIG layout, the MIG Pool Scheduler solves a pool-provisioning
problem at each control interval. Given the current layout-count vector
$\mathbf{n}^{\mathrm{cur}}=\mathbf{n}^{(h)}$, the observed tier distribution
$\hat{\mathbf{f}}^{(h)}$, the valid MIG layout set $\mathcal{K}$, and the
tier-to-size mapping $g$, the goal is to choose a candidate layout-count
vector $\mathbf{n}$ for interval $h+1$. Because each physical GPU must be
configured with one valid MIG layout, the MIG Pool Scheduler chooses layout
counts rather than an arbitrary instance pool; as in \autoref{sec:sys_model},
a candidate vector $\mathbf{n}$ induces
$c_d=\sum_{k\in\mathcal{K}} n_k v_{kd}$ for each $d\in\mathcal{D}$. To account
for layout changes, $z_k$ counts how many GPUs keep layout $k$ across the
interval boundary, and $\Delta=N-\sum_{k\in\mathcal{K}} z_k$ is the number of
GPUs that must be repartitioned. We formulate this layout-selection task as an Integer Linear Programming (ILP) problem. The objective in \eqref{eq:ilp_obj} minimizes the provisioning mismatch defined
in \eqref{eq:load_imbalance}, denoted by $\gamma$, while penalizing GPU
repartitioning through $\Delta$. The complete formulation is as follows:
\allowdisplaybreaks
\begin{align}
    & \textbf{minimize}
    & & \gamma + \mu \cdot \Delta \label{eq:ilp_obj} \\
    & \textbf{subject to:}
    & & \sum_{k \in \mathcal{K}} n_k = N \nonumber \\
    & & & c_d = \sum_{k \in \mathcal{K}} n_k v_{kd},
        & \forall d \in \mathcal{D} \nonumber \\
    & & & \gamma \geq
        c_{g(t)} - \hat{f}_t^{(h)}
        \sum_{t' \in \mathcal{T}} c_{g(t')},
        & \forall t \in \mathcal{T} \nonumber \\
    & & & \gamma \geq
        -\!\left(
        c_{g(t)} - \hat{f}_t^{(h)}
        \sum_{t' \in \mathcal{T}} c_{g(t')}
        \right),
        & \forall t \in \mathcal{T} \nonumber \\
    & & & z_k \leq n_k, \quad z_k \leq n_k^{\mathrm{cur}},
        & \forall k \in \mathcal{K} \nonumber \\
    & & & \Delta = N - \sum_{k \in \mathcal{K}} z_k \nonumber \\
    & & & n_k \in \mathbb{Z}_{\geq 0},\; z_k \in \mathbb{Z}_{\geq 0},\;
        \gamma \geq 0. \nonumber
\end{align}
In this formulation, $n_k$ is the number of GPUs assigned to MIG layout $k$,
and $c_d$ is the resulting number of size-$d$ MIG instances. The constraints fix the GPU budget, induce the candidate pool composition,
linearize the maximum absolute provisioning mismatch, and charge
repartitioned GPUs through $z_k$ and $\Delta$. The objective minimizes this
provisioning mismatch while penalizing reconfiguration by $\mu$ per
repartitioned GPU.

\mypar{Scalable Solving Strategy}
The exact per-GPU assignment space is $|\mathcal{K}|^N$, but the objective
depends only on the layout-count vector $\mathbf{n}$. This reduces the
search space to
\[
    \binom{N+|\mathcal{K}|-1}{|\mathcal{K}|-1}.
\]
For small clusters, \sysname exhaustively enumerates this reduced space and
returns the optimal solution. For medium clusters, it invokes an ILP solver
with a strict time budget. For large clusters, it applies a Largest Deficit
First heuristic that greedily selects layouts reducing the most
under-provisioned preferred MIG size, with a tie-breaking preference for
layouts already in use.

\section{Evaluation}
\label{sec:evaluation}
\begin{figure*}[th!]
  \centering
  \begin{subfigure}{0.99\textwidth}
    \centering
    \includegraphics[width=\linewidth,clip]{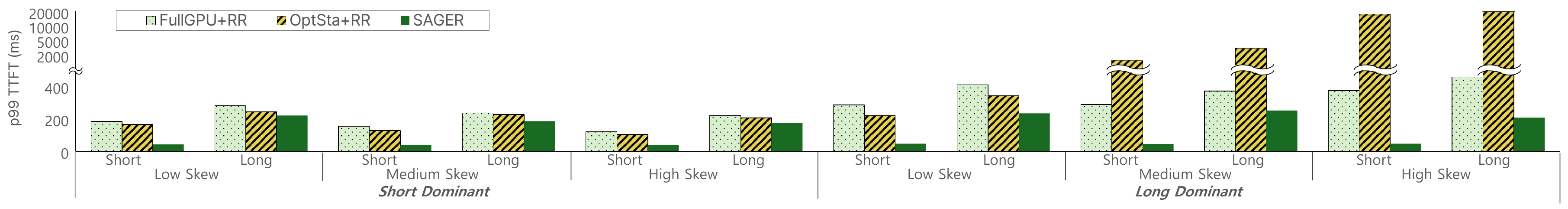}
    \subcaption{TTFT of \sysname{} and the baselines across varying workload skews.}
    \label{fig:e2e_ttft}
  \end{subfigure}
  \begin{subfigure}{0.99\textwidth}
    \centering
  \vspace{-3pt}
    \includegraphics[width=\linewidth,clip]{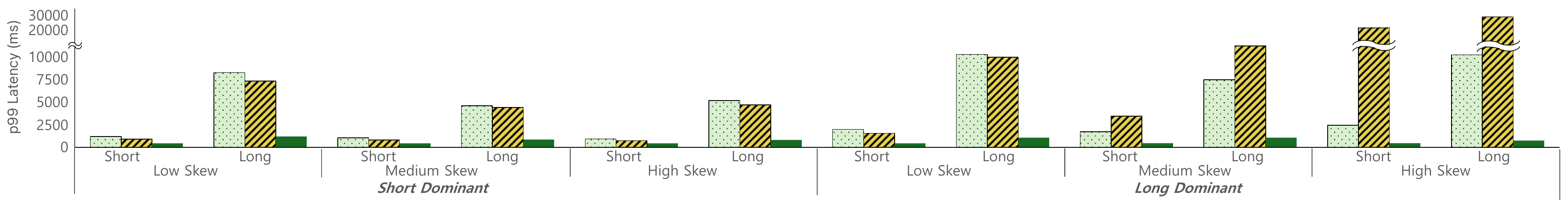}
    \subcaption{Per-invocation response latency of \sysname{} and the baselines across varying workload skews.}
    \label{fig:e2e_latency}
  \end{subfigure}
  \hfill
    \caption{End-to-end serving results under short- and long-dominant tier demand
    on the physical 8-GPU B200 testbed: (a) p99 TTFT and (b) p99 per-invocation response
    latency for \sysname{} versus static baselines. Low/medium/high skew increase
    the dominant tier's share from 40\% to 60\% and 80\% at a fixed total arrival
    rate.}
  \label{fig:e2e}
\end{figure*}
In this section, we evaluate \sysname{} on real MIG hardware. After describing
the setup (\autoref{sec:eval_setup}), we measure end-to-end serving performance
under skewed workload compositions with different input-length distributions
(\autoref{sec:eval_macro}), and evaluate the contribution of each system
component (\autoref{sec:eval_profiler}, \autoref{sec:eval_ablation}). We further examine scalability, performance
under uniform traffic, and system overhead
(\autoref{sec:eval_scalability}--\autoref{sec:eval_overhead}). 





\subsection{Experimental Setup}
\label{sec:eval_setup}
\mypar{Hardware Specifications}
We use two testbeds. Unless otherwise noted, experiments run on an 8-GPU
B200 single server with 72 CPU cores; Offline Profiler characterization (\autoref{sec:eval_profiler}) and overhead analysis (\autoref{sec:eval_overhead}) run on a separate 2-GPU H100 single server with 64 CPU cores. 

\mypar{Models}
We use three state-of-the-art, publicly available compact SLMs in the
evaluation: SmolLM2-1.7B~\cite{smollm2}, NVIDIA Nemotron-H
4B~\cite{nemotron-h}, and Salesforce xLAM-2-8B~\cite{xlam}. These models form
the deployed SLM replica set used by all systems. For length-aware configurations, the models instantiate the Short, Middle, and
Long tier configurations, respectively.


\mypar{Workloads}
We construct the serving request stream from agent-workload invocations aligned
with the three input-length tiers: GSM8K~\cite{dataset_gsm8k} for Short
reasoning, BFCL single-turn~\cite{dataset_bfcl} for Middle tool calling, and
BFCL multi-turn~\cite{dataset_bfcl} and SWE-style workloads~\cite{dataset_swe}
for Long agentic requests. Since these datasets do not provide production
arrival times, we synthesize arrivals for requests $r_i\in\mathcal{R}$ using
Poisson processes with varying request rates, as detailed in
\autoref{sec:eval_macro}.  

\mypar{Baselines}
All systems use vLLM~\cite{vllm} as the SLM serving backend; the baselines differ in GPU
sharing and routing policy. Round-robin baselines do not use this tier-matched dispatch; they route over the static serving pool as interchangeable endpoints.

\textbf{FullGPU+RR.}
This scheme uses vLLM's software-level GPU sharing: multiple vLLM replicas are
colocated on each unpartitioned GPU by capping each instance's GPU memory with
\texttt{--gpu-memory-utilization}, and requests are routed using round-robin.

\textbf{OptSta+RR.}
Following prior MIG-based serving studies~\cite{miso}, this scheme selects a static MIG layout offline, deploys one serving replica
per MIG instance, and routes requests using round-robin. For a conservative
comparison, OptSta+RR enumerates valid single-GPU MIG layouts and applies the
best layout uniformly across all GPUs for each evaluation trace.

\subsection{End-to-End Serving Performance}
\label{sec:eval_macro}
\mypar{Short- and Long-Dominant Workload Compositions}
Following recent agent-serving evaluation practice~\cite{continuum_cachettl},
requests arrive as independent Poisson processes for the Short, Middle, and
Long tiers. Each macro run lasts 10 minutes with
$\lambda_{\mathrm{total}}=120$ requests per second. We use short- and long-dominant workload
compositions to emulate control intervals where active sessions are dominated
by early short invocations or later long-context invocations. Low, medium, and
high skew use per-tier ratios of 4:3:3, 6:2:2, and 8:1:1, respectively; the
largest share is assigned to the Short tier in short-dominant runs and to the
Long tier in long-dominant runs. These compositions stress the queue imbalance
introduced in \autoref{sec:bg_motivation}: one tier's pool becomes overloaded
while other pools remain lightly loaded.

\mypar{TTFT}
As shown in \autoref{fig:e2e_ttft}, \sysname consistently reduces p99 TTFT,
measured from invocation arrival to the first generated token. Since TTFT
includes the time an invocation waits before service begins, it serves as an
observable proxy for queueing delay at the selected serving instance. Because
queueing delay grows super-linearly near saturation, p99 TTFT exposes the
overloaded pools that dominate the aggregate queueing objective in
\autoref{eq:problem_queue_obj}. \sysname keeps TTFT nearly flat across both workload compositions:
Short-tier TTFT stays within 38--44~ms, and Long-tier TTFT stays within
161--233~ms. In contrast, static baselines grow sharply as their fixed pools
saturate; under long-dominant skew, \sysname achieves up to $7.9\times$ lower
TTFT than FullGPU+RR, while OptSta+RR rises beyond 18~s. This indicates that
\sysname avoids queue growth by separating heterogeneous invocations and
reshaping capacity before the dominant tier diverges.

\mypar{Per-Invocation Response Latency}
As shown in \autoref{fig:e2e_latency}, the queueing reduction inferred from
TTFT propagates to p99 per-invocation response latency, measured from invocation
arrival to completion. Across the evaluated mixes, \sysname improves response
latency by $1.7\times$--$6.9\times$ in typical cases and by up to $44.9\times$ when
long-dominant demand makes the static MIG layout mismatch the workload. Even
with oracle trace-level layout selection, OptSta+RR can become worse than
unpartitioned FullGPU+RR sharing, showing that MIG partitioning helps only when
the layout matches demand at runtime. 
\begin{figure}[t!]
  \centering
  \begin{subfigure}{0.49\textwidth}
    \centering
    \includegraphics[width=\linewidth,clip]{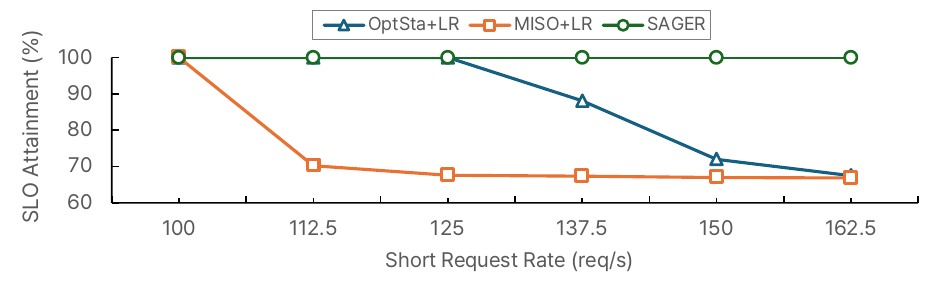}
    \subcaption{SLO attainment across varying Short-tier request rates.}
    \label{fig:ablation_profiler_short}
  \end{subfigure}
  \begin{subfigure}{0.49\textwidth}
    \centering
  \vspace{-2pt}
    \includegraphics[width=\linewidth,clip]{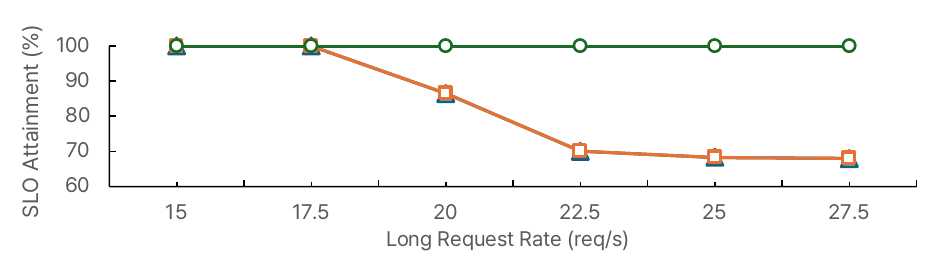}
    \subcaption{SLO attainment across varying Long-tier request rates.}
    \label{fig:ablation_profiler_lonh}
  \end{subfigure}
    \vspace{-5pt}
    \caption{Offline Profiler mapping validation under tier-specific overload on the
    2-GPU H100 testbed: total SLO attainment across all tiers as the dominant
    tier's request rate increases for (a) Short-tier and (b) Long-tier overload.
    The remaining tiers are fixed at 5 requests per second.}
  \label{fig:ablation_profiler}
  \vspace{-3pt}
\end{figure}

\subsection{Offline Profiler Mapping Validation}
\label{sec:eval_profiler}
This experiment evaluates whether the Offline Profiler's tier-to-size mapping
preserves latency-SLO feasibility while leaving enough GPU capacity for
additional replicas under overload. Because this experiment isolates the
tier-to-size provisioning decision, we include MISO~\cite{miso} as a provisioning baseline:
MISO also selects MIG partitions using profiled performance information, but it
optimizes per-job speedup for a set of co-located jobs rather than tier-level
serving capacity under request arrivals. For this component-level study, we
compare against OptSta+LR and MISO+LR, where the +LR suffix denotes replacing
round-robin with the Length-aware Router while holding the serving pool fixed.
OptSta+LR keeps the same static OptSta pool. MISO+LR uses MISO's MIG-partitioning policy~\cite{miso} to choose a static MIG layout from profiled performance information, and uses the same Length-aware Router for
dispatch. To isolate the tier-to-size mapping from routing policy, all three systems use
the same Length-aware Router---unlike the OptSta+RR baseline in
\autoref{sec:eval_setup}---so the comparison isolates provisioning decisions rather than routing policy, and the resulting serving pools are kept fixed throughout the
sweep. We sweep the dominant tier's rate while
keeping other tiers at low background load and report total SLO attainment
across all tiers, defined as the fraction of all invocations whose TTFT
satisfies their tier-level target $\mathrm{TTFT}\le\tau_{t_i}$~\cite{dynamollm}.
We use $\tau_S/\tau_M/\tau_L=250/400/2000$~ms. As shown in
\autoref{fig:ablation_profiler}, \sysname{} maintains near-100\% attainment
across both overload sweeps, whereas OptSta+LR and MISO+LR degrade after the
overloaded tier's knee and fall below $70\%$ attainment. MISO+LR optimizes MIG
partitions for per-job execution speedup, but it does not provision replicas
according to tier-level arrival pressure; once a tier is overloaded, queueing
delay continues to grow. By assigning tiers to compact SLO-feasible slices,
the Offline Profiler lets \sysname{} fit more overloaded-tier replicas within
the same GPU budget.


\subsection{Ablation Study}
\label{sec:eval_ablation}
\begin{figure}[t!]
    \centering
    \begin{subfigure}[t]{0.49\columnwidth}
        \centering
        \includegraphics[width=\columnwidth]{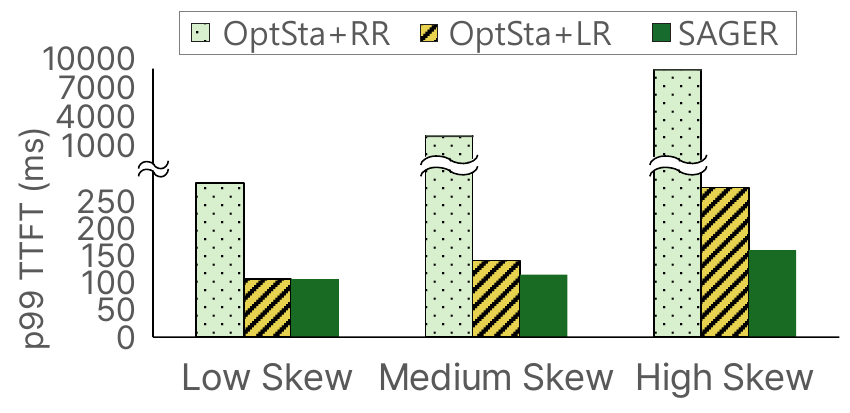}
        \subcaption{p99 TTFT across varying skew levels.}
        \label{fig:ablation_ttft}
    \end{subfigure}%
    \hfill%
    \begin{subfigure}[t]{0.49\columnwidth}
        \centering
        \includegraphics[width=\columnwidth]{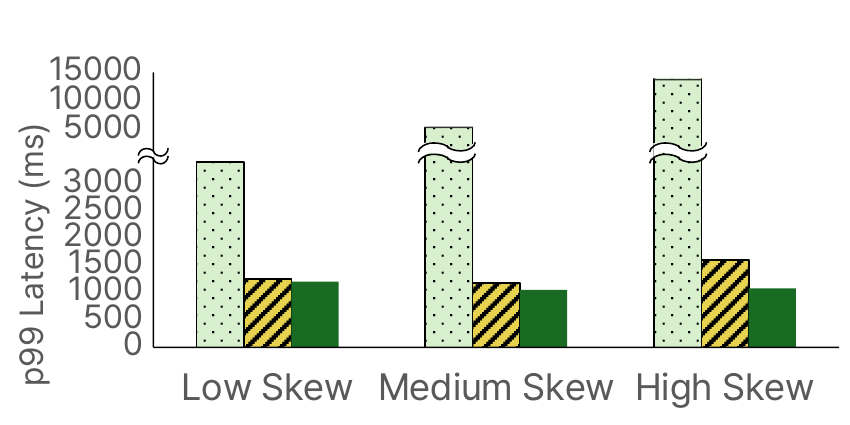}
        \subcaption{p99 per-invocation response latency across varying skew levels.}
        \label{fig:ablation_latency}
    \end{subfigure}
    \caption{Ablation on the physical 8-GPU B200 testbed across skew levels: (a) p99 TTFT and (b) p99 per-invocation response latency, computed over the combined short-dominant and long-dominant traces for OptSta+RR, OptSta+LR, and \sysname{}. OptSta+LR isolates the benefit of the Length-aware Router, while \sysname{} adds the MIG Pool Scheduler.}
    \label{fig:ablation}
\end{figure}

To measure incremental component gains, we evaluate three configurations:
OptSta+RR, OptSta+LR, and \sysname{}. OptSta+LR replaces round-robin
routing with the Length-aware Router while keeping the static OptSta pool;
\sysname{} further adds the MIG Pool Scheduler. For each skew level, we
evaluate the variants under both the short-
and long-dominant workload compositions from \autoref{sec:eval_macro}; the
plotted points summarize the resulting p99 metrics across these two
compositions. \autoref{fig:ablation} shows that OptSta+LR reduces TTFT and p99 response latency by steering requests to the least-loaded replica within each tier-matched pool, mitigating head-of-line blocking. The MIG Pool Scheduler further improves
performance by reshaping the serving pool, reallocating GPU capacity to create
additional serving instances for the overloaded tier. This advantage becomes
more pronounced as skew increases, where static partitioning increasingly
struggles to absorb the shifted demand. At high skew, \autoref{fig:ablation_ttft} shows that p99 TTFT drops from
$9.56$~s with OptSta+RR to $0.16$~s with \sysname{}, while
\autoref{fig:ablation_latency} shows p99 response latency dropping from
$14.3$~s to $1.07$~s. This corresponds to about $60\times$ and about
$13\times$ reductions, respectively, showing that routing and MIG-pool
reshaping contribute complementary gains.

\subsection{Scalability}
\label{sec:eval_scalability}
\begin{figure}[t!]
    \centering
    \newcommand{\figheight}{0.18\textheight}

    \begin{subfigure}[t]{0.49\columnwidth}
        \centering
        \adjustbox{height=\figheight,max width=\linewidth}{%
            \includegraphics{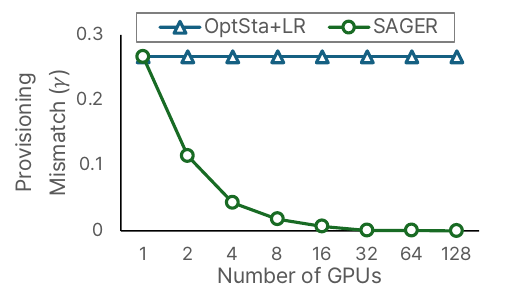}%
        }
        \subcaption{Provisioning mismatch across varying numbers of GPUs.}
        \label{fig:scalability}
    \end{subfigure}%
    \hfill%
    \begin{subfigure}[t]{0.49\columnwidth}
        \centering
        \adjustbox{height=\figheight,max width=\linewidth}{%
            \includegraphics{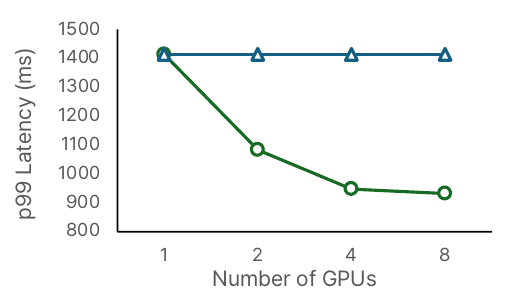}%
        }
        \subcaption{p99 response latency across varying numbers of GPUs.}
        \label{fig:scalability_latency}
    \end{subfigure}

    \caption{Scalability with cluster size: (a) provisioning mismatch $\gamma$
    under a fixed tier mix and (b) measured p99 response latency on the 8-GPU B200 testbed.}
    \label{fig:scalability_total}
    \vspace{-3mm}
\end{figure}

We evaluate scalability in two steps. First, we fix the tier-demand
distribution and vary the GPU budget from 1 to 128 GPUs, measuring the
provisioning mismatch $\gamma$ without running serving traffic
(\autoref{fig:scalability}). Second, we run the corresponding serving workload on the physical 8-GPU testbed and measure p99 response latency for realizable cluster sizes (\autoref{fig:scalability_latency}). OptSta+LR retains a large provisioning mismatch because it applies a single layout uniformly across all GPUs, so adding GPUs scales the pool without changing its composition. In contrast, \sysname{} can assign different layouts to different GPUs and drives the mismatch close to zero as more layout combinations become feasible; by 128 GPUs, its provisioning mismatch is nearly zero. The measured 8-GPU latency confirms that better pool matching translates into lower response latency within the realizable testbed range.

Because the tier mix is fixed and both systems use length-aware routing, this gain comes from mixing MIG layouts across GPUs rather than from runtime adaptation. A static pool with mixed layouts could therefore achieve the same match if the tier mix were known in advance. Once the mix shifts, however, any fixed pool can become mismatched, as \autoref{fig:motiv_c} illustrates on a single GPU, whereas \sysname{} re-optimizes the layout for the new mix.

\subsection{Load Sensitivity under Uniform Traffic}
\label{sec:eval_uniform}
\begin{figure}[t!]
    \centering
    \includegraphics[width=1\columnwidth,clip]{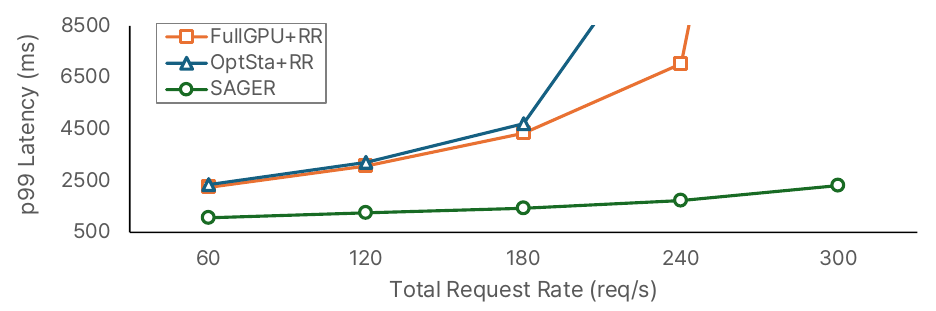}
    \caption{p99 per-invocation response latency under a uniform tier mix measured on the physical 8-GPU B200 testbed.}
    \label{fig:uniform_traffic}
\end{figure}

We next evaluate the uniform setting, which is most favorable to static
provisioning: no tier dominates, and a fixed layout matches the average demand
by construction. We sweep the total request rate at equal
per-tier rates and measure p99 response latency, isolating the benefit of
handling tier-level invocation heterogeneity itself. As shown in \autoref{fig:uniform_traffic}, both baselines' p99 response latency
grows super-linearly. Because round-robin baselines treat the static serving pool as
interchangeable endpoints, they do not maintain tier-separated queues.
As a result, heterogeneous invocations can interfere through head-of-line
blocking, and this effect compounds as load rises. 
At the highest offered load,
\sysname{} is up to $29.9\times$ faster, widening the sustainable operating
range because tier separation lets each pool degrade only at its own profiled
capacity knee. In this uniform setting, the benefit comes primarily from the
Length-aware Router: no layout adaptation is needed, consistent with
\autoref{sec:eval_ablation}.

\begin{table}[t]
\centering
\caption{MIG Pool Scheduler solve time as the number of GPUs $N$ increases. Solve time
stays below 30~ms up to $N{=}128$.}

\label{tab:ilp-scale}
\small
\begin{tabular}{rrr}
\toprule
$N$ & \textbf{Solve Time (ms)} & \textbf{Strategy} \\
\midrule
2   & 0.29  & Exhaustive      \\
4   & 1.26  & Exhaustive      \\
8   & 4.4   & ILP             \\
16  & 10.0  & ILP             \\
32  & 25.2  & ILP             \\
64  & 27.8  & ILP / Heuristic \\
128 & 7.9   & Heuristic       \\
\bottomrule
\end{tabular}
\vspace{2pt}
\end{table}

\subsection{Overhead Analysis}
\label{sec:eval_overhead}
We report overhead according to how often each component runs. The Offline Profiler
runs once before serving. Its tier-size profiling jobs are independent and can
run in parallel when compatible MIG instances are available. In our H100
testbed, the Offline Profiler constructs the
Short/Middle/Long tier-to-size mapping in about 9.8 minutes wall-clock, and a
conservative all-pair sweep over three tiers and three MIG sizes is bounded by
20 minutes. Even the upper end is paid entirely before serving begins and
accounts for less than 1.4\% of a one-day serving window. The Length-aware Router runs on
every request, and its tier classification and load lookup remain below
$1~\mu$s on the critical path. The MIG Pool Scheduler runs only when the control loop
considers pool reshaping. As shown in \autoref{tab:ilp-scale}, its optimization
time remains below 30~ms as the number of GPUs scales to $N{=}128$, even though the
profile-count search space grows by several orders of magnitude. The dominant per-reconfiguration cost is physical pool update time: MIG
reconfiguration takes 10.14~s and server re-initialization takes about 51~s on
average, for a total of 61.14~s. Even if incurred once, this accounts for only
0.07\% of a one-day serving window.

\section{Related Work}
\mypar{SLMs for Agentic AI}
Compact, specialized SLMs can serve many agent subtasks at lower cost than
larger LLMs through targeted fine-tuning, agent-oriented training, tool-use
specialization, and domain-specific deployment~\cite{effgen,xlam,nvidia_slm,roslm,tinyagent,slm_effect}. These works motivate replacing many agent invocations with compact models, but
leave open how the selected SLM replicas should be provisioned and shared on
real GPUs.

\mypar{LLM Serving over GPU Clusters}
Modern serving runtimes such as vLLM~\cite{vllm} and SGLang~\cite{sglang}
improve LLM serving through continuous batching and efficient memory
management, and are commonly deployed on clusters managed by general-purpose
orchestrators such as Kubernetes~\cite{k8s} and Slurm~\cite{slurm}. Both can allocate MIG instances to workloads~\cite{nvidia_gpu_operator_mig,slurm_gres_conf },
but they treat the allocated GPU resources as fixed and do not optimize the partition layout for inference demand. Moreover, the default request routing in Kubernetes is unaware of request length and per-request SLOs. LLM-specific
layers on Kubernetes, such as KServe~\cite{kserve} and AIBrix~\cite{aibrix}, add cache- and load-aware routing and replica autoscaling. However, they
operate over replicas with preconfigured GPU resources, and do not jointly
adapt MIG partitioning and length-aware routing to a changing invocation mix.

\mypar{Orchestration over Shared GPUs}
MISO~\cite{miso} and MIGER~\cite{miger} optimize job placement across MIG
instances to improve aggregate throughput, but do not adapt to
post-deployment traffic or per-invocation SLO requirements. Without jointly
adapting fine-grained request routing and serving capacity, heterogeneous
invocations can still cause head-of-line blocking in shared queues, while
time-varying invocation mixes can lead to capacity mismatch.

\section{Conclusion}
In this paper, we present \sysname{}, an SLM-agent serving system for shared,
partitioned GPUs that addresses queueing inefficiency from heterogeneous
dependent invocations and time-varying tier demand. \sysname{} combines an
Offline Profiler, Length-aware Router, and MIG Pool Scheduler to enforce
profiled latency-SLO feasibility with tier-to-size mappings, route invocations
to tier-matched queues, and reshape the partition pool as observed demand
shifts. Experiments on real MIG hardware with three SLMs show that \sysname{}
reduces p99 per-invocation response latency by up to $44.9\times$ over static,
length-agnostic baselines while consistently meeting latency objectives under
dynamic workloads.

\bibliography{sections/8_reference}

@inproceedings{dynamollm,
   title={DynamoLLM: Designing LLM Inference Clusters for Performance and Energy Efficiency},
   booktitle={2025 IEEE International Symposium on High Performance Computer Architecture (HPCA)},
   publisher={IEEE},
   author = {Stojkovic, Jovan and Zhang, Chaojie and Goiri, {\'I}{\~n}igo and Torrellas},
   year={2025},
   month=Mar, pages={1348–1362} }

@misc{hf-agent-traces,
  title        = {Agent Traces Dataset},
  author       = {{Hugging Face Community}},
  year         = {2025},
  howpublished = {\url{https://huggingface.co/datasets?filter=format:agent-traces}},
  note         = {Accessed: 2026-07-30}
}

@misc{nvidia_mig,
  author       = {{NVIDIA Corporation}},
  title        = {{NVIDIA Multi-Instance GPU}},
  howpublished = {\url{https://www.nvidia.com/en-us/technologies/multi-instance-gpu/}},
  note         = {Accessed: 2026-08-01}
}

@article{smollm2,
  title={SmolLM2: When Smol Goes Big--Data-Centric Training of a Small Language Model},
  author={Allal, Loubna Ben and Lozhkov, Anton and Bakouch, Elie},
  journal={arXiv preprint arXiv:2502.02737},
  year={2025}
}

@article{nemotron-h,
  title={Nemotron-H: A Family of Accurate and Efficient Hybrid Mamba-Transformer Models},
  author={Blakeman, Aaron and Basant, Aarti and Khattar, Abhinav},
  journal={arXiv preprint arXiv:2504.03624},
  year={2025}
}

@inproceedings{xlam,
    title = "x{LAM}: A Family of Large Action Models to Empower {AI} Agent Systems",
    author = "Zhang, Jianguo  and
      Lan, Tian  and
      Zhu, Ming",
    editor = "Chiruzzo, Luis  and
      Ritter, Alan  and
      Wang, Lu",
    booktitle = "Proceedings of the 2025 Conference of the Nations of the {A}mericas Chapter of the {A}ssociation for {C}omputational {L}inguistics: Human Language Technologies (Volume 1: Long Papers)",
    month = apr,
    year = "2025",
    address = "Albuquerque, New Mexico",
    publisher = "Association for Computational Linguistics",
    pages = "11583--11597",
    ISBN = "979-8-89176-189-6"
}

@article{dataset_gsm8k,
  title={Training Verifiers to Solve Math Word Problems},
  author={Cobbe, Karl and Kosaraju, Vineet and Bavarian, Mohammad},
  journal={arXiv preprint arXiv:2110.14168},
  year={2021}
}

@misc{kserve,
title = {{KServe}},
author = {{The KServe Authors}},
year = {2026},
url = {https://github.com/kserve/kserve},
note = {Accessed on 2026-05-19},
}

@misc{slurm,
  author = {{SchedMD}},
  title  = {{Slurm Workload Manager Documentation}},
  year   = {2025},
  url    = {https://slurm.schedmd.com/documentation.html},
  note   = {Accessed on 2026-05-19},
}

@inproceedings{dataset_bfcl,
author = {Patil, Shishir G. and Mao, Huanzhi and Yan, Fanjia.},
title = {The berkeley function calling leaderboard (BFCL): from tool use to agentic evaluation of large language models},
year = {2025},
publisher = {JMLR.org},
booktitle = {Proceedings of the 42nd International Conference on Machine Learning},
articleno = {1932},
numpages = {22},
location = {Vancouver, Canada},
series = {ICML'25}
}

@inproceedings{dataset_swe,
author = {Yang, John and Jimenez, Carlos E. and Wettig, Alexander},
title = {SWE-agent: agent-computer interfaces enable automated software engineering},
year = {2024},
isbn = {9798331314385},
publisher = {Curran Associates Inc.},
address = {Red Hook, NY, USA},
booktitle = {Proceedings of the 38th International Conference on Neural Information Processing Systems},
articleno = {1601},
numpages = {125},
location = {Vancouver, BC, Canada},
series = {NIPS '24}
}

@misc{k8s,
  title        = {Kubernetes Documentation},
  author       = {{The Kubernetes Authors}},
  howpublished = {\url{https://kubernetes.io/docs/home/}},
  year         = {2026},
  note         = {Accessed: 2026-05-21}
}

@inproceedings{miso,
author = {Li, Baolin and Patel, Tirthak and Samsi, Siddharth},
title = {MISO: exploiting multi-instance GPU capability on multi-tenant GPU clusters},
year = {2022},
isbn = {9781450394147},
publisher = {Association for Computing Machinery},
address = {New York, NY, USA},
booktitle = {Proceedings of the 13th Symposium on Cloud Computing},
pages = {173–189},
numpages = {17},
location = {San Francisco, California},
series = {SoCC '22}
}

@article{slm_effect,
  title={Small language models for efficient agentic tool calling: Outperforming large models with targeted fine-tuning},
  author={Jhandi, Polaris and Kazi, Owais and Subramanian, Shreyas},
  journal={arXiv preprint arXiv:2512.15943},
  year={2025}
}

@article{helium_agentic_serving,
author = {Wadlom, Noppanat and Shen, Junyi and Lu, Yao},
title = {Efficient LLM Serving for Agentic Workflows: A Data Systems Perspective},
year = {2026},
issue_date = {June 2026},
publisher = {Association for Computing Machinery},
address = {New York, NY, USA},
volume = {4},
number = {3},
url = {https://doi.org/10.1145/3802046},
doi = {10.1145/3802046},
journal = {Proc. ACM Manag. Data},
month = may,
articleno = {169},
numpages = {29}
}

@inproceedings{li2025review_llm_agents,
    title = "A Review of Prominent Paradigms for {LLM}-Based Agents: Tool Use, Planning (Including {RAG}), and Feedback Learning",
    author = "Li, Xinzhe",
    editor = "Rambow, Owen  and
      Wanner, Leo  and
      Apidianaki, Marianna",
    booktitle = "Proceedings of the 31st International Conference on Computational Linguistics",
    month = jan,
    year = "2025",
    address = "Abu Dhabi, UAE",
    publisher = "Association for Computational Linguistics",
    pages = "9760--9779"
}

@INPROCEEDINGS{cost_dynamic_reasoning,
  author={Kim, Jiin and Shin, Byeongjun and Chung, Jinha and Rhu, Minsoo},
  booktitle={2026 IEEE International Symposium on High Performance Computer Architecture (HPCA)}, 
  title={The Cost of Dynamic Reasoning: Demystifying AI Agents and Test-Time Scaling from an AI Infrastructure Perspective}, 
  year={2026},
  volume={},
  number={},
  pages={1-16},
  doi={10.1109/HPCA68181.2026.11408569}}

@inproceedings{roslm,
    title = "Ro-{SLM}: Onboard Small Language Models for Robot Task Planning and Operation Code Generation",
    author = "Wang, Wenhao  and
      Li, Yanyan  and
      Jiao, Long",
    editor = "Liakata, Maria  and
      Moreira, Viviane P.  and
      Zhang, Jiajun  and
      Jurgens, David",
    booktitle = "Findings of the {A}ssociation for {C}omputational {L}inguistics: {ACL} 2026",
    month = jul,
    year = "2026",
    address = "San Diego, California, United States",
    publisher = "Association for Computational Linguistics",
    pages = "34436--34460",
    ISBN = "979-8-89176-395-1"
}

@article{effgen,
  title={Effgen: Enabling small language models as capable autonomous agents},
  author={Srivastava, Gaurav and Hussain, Aafiya and Wang, Chi},
  journal={arXiv preprint arXiv:2602.00887},
  year={2026}
}

@article{nvidia_slm,
  title={Small language models are the future of agentic ai},
  author={Belcak, Peter and Heinrich, Greg and Diao, Shizhe},
  journal={arXiv preprint arXiv:2506.02153},
  year={2025}
}

@article{slm_agent_survey,
  title={Small language models for agentic systems: A survey of architectures, capabilities, and deployment trade offs},
  author={Sharma, Raghav and Mehta, Manan},
  journal={arXiv preprint arXiv:2510.03847},
  year={2025}
}

@inproceedings{parrot,
author = {Lin, Chaofan and Han, Zhenhua and Zhang, Chengruidong},
title = {Parrot: efficient serving of LLM-based applications with semantic variable},
year = {2024},
isbn = {978-1-939133-40-3},
publisher = {USENIX Association},
address = {USA},
booktitle = {Proceedings of the 18th USENIX Conference on Operating Systems Design and Implementation},
articleno = {50},
numpages = {17},
location = {Santa Clara, CA, USA},
series = {OSDI'24}
}

@article{autellix,
  title={Autellix: An efficient serving engine for llm agents as general programs},
  author={Luo, Michael and Shi, Xiaoxiang and Cai, Colin},
  journal={arXiv preprint arXiv:2502.13965},
  year={2025}
}

@article{continuum_cachettl,
  title={Continuum: Efficient and robust multi-turn LLM agent scheduling with KV cache time-to-live},
  author={Li, Hanchen and He, Runyuan and Mang, Qiuyang},
  journal={arXiv preprint arXiv:2511.02230},
  year={2025}
}

@article{gupta2026smalllanguagemodelsslms,
  title={Small Language Models (SLMs) Can Still Pack a Punch: A survey (updated 2026)},
  author={Gupta, Akanksha and Thomas, Bijo and Asnani, Harshita},
  journal={arXiv preprint arXiv:2501.05465},
  year={2025}
}

@misc{gartner_small_models,
  title        = {Gartner Predicts by 2027, Organizations Will Use Small, Task-Specific AI Models Three Times More Than General-Purpose Large Language Models},
  author       = {{Gartner}},
  howpublished = {\url{https://www.gartner.com/en/newsroom/press-releases/2025-04-09-gartner-predicts-by-2027-organizations-will-use-small-task-specific-ai-models-three-times-more-than-general-purpose-large-language-models}},
  year         = {2025},
  note         = {Accessed: 2026-07-17}
}

@misc{grandview_slm_market,
  title        = {Small Language Model Market Size Report, 2024--2030},
  author       = {{Grand View Research}},
  howpublished = {\url{https://www.grandviewresearch.com/industry-analysis/small-language-model-market-report}},
  year         = {2024},
  note         = {Accessed: 2026-07-17}
}

@inproceedings{vllm,
author = {Kwon, Woosuk and Li, Zhuohan and Zhuang, Siyuan},
title = {Efficient Memory Management for Large Language Model Serving with PagedAttention},
year = {2023},
isbn = {9798400702297},
publisher = {Association for Computing Machinery},
address = {New York, NY, USA},
url = {https://doi.org/10.1145/3600006.3613165},
doi = {10.1145/3600006.3613165},
booktitle = {Proceedings of the 29th Symposium on Operating Systems Principles},
pages = {611–626},
numpages = {16},
location = {Koblenz, Germany},
series = {SOSP '23}
}

@inproceedings{sglang,
author = {Zheng, Lianmin and Yin, Liangsheng and Xie, Zhiqiang},
title = {SGLang: efficient execution of structured language model programs},
year = {2024},
isbn = {9798331314385},
publisher = {Curran Associates Inc.},
address = {Red Hook, NY, USA},
booktitle = {Proceedings of the 38th International Conference on Neural Information Processing Systems},
articleno = {2000},
numpages = {27},
location = {Vancouver, BC, Canada},
series = {NIPS '24}
}

@misc{nvidia_mps,
  author       = {{NVIDIA Corporation}},
  title        = {{NVIDIA Multi-Process Service Documentation}},
  year         = {2026},
  howpublished = {\url{https://docs.nvidia.com/deploy/mps/latest/index.html}},
  note         = {Accessed: 2026-07-20}
}

@inproceedings{miger,
author = {Zhang, Bowen and Li, Shuxin and Li, Zhuozhao},
title = {MIGER: Integrating Multi-Instance GPU and Multi-Process Service for Deep Learning Clusters},
year = {2024},
isbn = {9798400717932},
publisher = {Association for Computing Machinery},
address = {New York, NY, USA},
booktitle = {Proceedings of the 53rd International Conference on Parallel Processing},
pages = {504–513},
numpages = {10},
location = {Gotland, Sweden},
series = {ICPP '24}
}

@misc{nvidia_gpu_consolidation,
  title        = {Maximize AI Infrastructure Throughput by Consolidating Underutilized GPU Workloads},
  author       = {Desai, Sagar and Margolin, Adi},
  howpublished = {\url{https://developer.nvidia.com/blog/maximize-ai-infrastructure-throughput-by-consolidating-underutilized-gpu-workloads/}},
  year         = {2026},
  month        = mar,
  note         = {Accessed: 2026-07-22}
}

@article{Villarrubia_2026,
  title={A comprehensive evaluation of spatial co-execution on GPUs using MPS and MIG technologies: J. Villarrubia et al.},
  author={Villarrubia, Jorge and Costero, Luis and Igual, Francisco D and Olcoz, Katzalin},
  journal={The Journal of Supercomputing},
  volume={82},
  number={4},
  pages={175},
  year={2026},
  publisher={Springer}
}

@inproceedings{llm_agent_medicine_survey,
    title = "A Survey of {LLM}-based Agents in Medicine: How far are we from Baymax?",
    author = "Wang, Wenxuan  and
      Ma, Zizhan  and
      Wang, Zheng",
    editor = "Che, Wanxiang  and
      Nabende, Joyce  and
      Shutova, Ekaterina  and
      Pilehvar, Mohammad Taher",
    booktitle = "Findings of the {A}ssociation for {C}omputational {L}inguistics: {ACL} 2025",
    month = jul,
    year = "2025",
    address = "Vienna, Austria",
    publisher = "Association for Computational Linguistics",
    url = "https://aclanthology.org/2025.findings-acl.539/",
    doi = "10.18653/v1/2025.findings-acl.539",
    pages = "10345--10359",
    ISBN = "979-8-89176-256-5"
}

@inproceedings{llm_agent_finance_survey,
author = {Ding, Han and Li, Yinheng and Wang, Junhao},
title = {Large Language Model Agent in Financial Trading: A Survey},
year = {2026},
isbn = {9798400722288},
publisher = {Association for Computing Machinery},
address = {New York, NY, USA},
url = {https://doi.org/10.1145/3802463.3802475},
doi = {10.1145/3802463.3802475},
booktitle = {Proceedings of the 2026 9th International Conference on Computers in Management and Business},
pages = {76–83},
numpages = {8},
location = {Tokyo, Japan},
series = {ICCMB '26}
}

@misc{nvidia_vera_rubin,
  author       = {{NVIDIA Corporation}},
  title        = {{NVIDIA Vera Rubin Opens Agentic AI Frontier}},
  year         = {2026},
  howpublished = {\url{https://nvidianews.nvidia.com/news/nvidia-vera-rubin-platform}},
  note         = {Accessed: 2026-07-16}
}

@misc{nvidia_gpu_operator_mig,
  author       = {{NVIDIA Corporation}},
  title        = {{GPU Operator with MIG}},
  year         = {2026},
  howpublished = {\url{https://docs.nvidia.com/datacenter/cloud-native/gpu-operator/latest/gpu-operator-mig.html}},
  note         = {Accessed: 2026-07-16}
}

@misc{slurm_gres_conf,
  author       = {{SchedMD}},
  title        = {{gres.conf --- Slurm Workload Manager}},
  year         = {2026},
  howpublished = {\url{https://slurm.schedmd.com/gres.conf.html}},
  note         = {Accessed: 2026-07-16}
}

@inproceedings{tinyagent,
    title = "{T}iny{A}gent: Function Calling at the Edge",
    author = "Erdogan, Lutfi Eren  and
      Lee, Nicholas  and
      Jha, Siddharth",
    editor = "Hernandez Farias, Delia Irazu  and
      Hope, Tom  and
      Li, Manling",
    booktitle = "Proceedings of the 2024 Conference on Empirical Methods in Natural Language Processing: System Demonstrations",
    month = nov,
    year = "2024",
    address = "Miami, Florida, USA",
    publisher = "Association for Computational Linguistics",
    pages = "80--88"
}

@article{aibrix,
  title={AIBrix: Towards Scalable, Cost-Effective Large Language Model Inference Infrastructure},
  author={Team, The AIBrix and Shan, Jiaxin and Gupta, Varun},
  journal={arXiv preprint arXiv:2504.03648},
  year={2025}
}

\end{document}